\documentclass[Afour,sagev,times]{sagej}
\usepackage{amsmath,amssymb}
\usepackage{graphicx}
\usepackage{bm}
\usepackage{moreverb,url}
\usepackage[caption=false]{subfig}
\usepackage[colorlinks,bookmarksopen,bookmarksnumbered,citecolor=red,urlcolor=red]{hyperref}
\newcommand\BibTeX{{\rmfamily B\kern-.05em \textsc{i\kern-.025em b}\kern-.08em
T\kern-.1667em\lower.7ex\hbox{E}\kern-.125emX}}

\def\volumeyear{2016}

\begin{document}

\runninghead{Goislot et al.}

\title{Coherent Pump-Probe Imaging of Contact Defects Using Unknown Pump-Induced Contact Modulation}

\author{Pierre Goislot\affilnum{1,2}, Guillemette Ribay\affilnum{1}, Lynda Chehami\affilnum{2} and Emmanuel Moulin\affilnum{2} }

\affiliation{\affilnum{1}Université Paris-Saclay, CEA, List, Palaiseau, France\\
\affilnum{2}Université Polytechnique Hauts de France, CNRS, Université Lille, UMR 8520-IEMN-Institut d'Electronique de Microélectronique et de Nanotechnologie, F-59313 Valenciennes, France.}

\corrauth{Pierre Goislot, Institut Langevin, 1 rue Jussieu, 75005 Paris}

\email{pierre.goislot@gmail.com}

\begin{abstract}
This paper presents a coherent pump-probe imaging approach for detecting and localizing contact defects under monochromatic and random pumping. Low-frequency vibrations (the pump) induce time-varying contact conditions at the defect, thereby modulating the scattering of ultrasonic guided waves (the probes) interacting with it. Using these probe signals, we introduce a differential matrix and show that it is theoretically of rank one under an amplitude-only modulation assumption. A singular value decomposition (SVD) of this matrix yields two dominant singular vectors, a modulation vector describing the amplitude modulation of successive probes and an ultrasonic vector carrying defect scattering and propagation information. Unlike previous coherent pump-probe imaging approaches, this enables blind extraction of defect-induced modulation without knowledge of the vibration at the defect or its relationship to probe modulation. We also propose inter-transmitter resynchronization, allowing the modulation vectors to correct the SVD sign ambiguity affecting the ultrasonic vectors used for coherent imaging. Experiments on a PZT-instrumented aerospace composite plate demonstrate defect localization under monochromatic and broadband noise-like pumping spanning 100-1000 Hz, representative of aeronautical structural vibrations. These results open the way toward pseudo-passive nonlinear ultrasonic imaging for Structural Health Monitoring, using ambient vibrations as the pump and active ultrasonic probes, thereby eliminating the need for dedicated pumping instrumentation.
\end{abstract}

\keywords{Guided elastic waves, pump–probe imaging, amplitude modulation, nonlinear ultrasonics, random excitation, contact defects, structural health monitoring.}

\maketitle

\section{Introduction}
Contact-type defects, including closed cracks, weakly bonded interfaces, and delaminations, remain challenging to detect using conventional ultrasonic nondestructive techniques. Because their opposing faces may remain partially in contact, such defects can exhibit weak acoustic-impedance contrast and consequently generate limited linear scattering \cite{Brotherhood_2003,Ohara_2007,Ohara_2011}. Under sufficiently strong mechanical excitation, such as high-amplitude ultrasonic waves or low-frequency structural vibrations, these interfaces can nevertheless exhibit pronounced nonlinear responses arising from opening--closing motion, friction, hysteresis, or variations in local contact stiffness. This behavior is commonly referred to as contact acoustic nonlinearity (CAN) \cite{Donskoy_2001,Solodov_2002,Broda_2014,Gorski_2024,Gusev_2010,Pieczonka_2015}. Exploiting CAN is particularly attractive for Structural Health Monitoring (SHM) using guided elastic waves, because linear defect echoes are often masked by direct waves travelling from transmitter to receiver, or by reflections from boundaries and other structural features, requiring a pristine baseline to isolate the defect contribution \cite{Croxford_2007a}. In contrast, CAN can theoretically provide signatures directly associated with the contact defect, enabling baseline-free detection and localization.

Several nonlinear approaches have been proposed for contact-defect detection and localization. Harmonic methods exploit energy transfer from the excitation frequency to higher harmonics and have been applied to impact-damage imaging in Carbon Fiber Reinforced Polymer (CFRP) plates \cite{Andreades_2020,Ma_2025a} and to crack detection in aluminum plates \cite{Zhou_2017}. The Scaling Subtraction Method identifies the lack of amplitude scaling by comparing ultrasonic responses acquired at different excitation levels and has notably been applied to impact-damage detection and localization in CFRP plates \cite{Porcu_2017,Ma_2025}. Both approaches typically require high-amplitude ultrasonic excitation and may therefore be affected by nonlinearities originating from the transducers or acquisition electronics.

Vibro-acoustic modulation (VAM) instead combines a low-frequency pump that modifies the contact configuration of the defect with a low-amplitude, high-frequency ultrasonic probe that records the resulting time-varying response of the defect, thereby giving rise to an amplitude-modulated ultrasonic signal. This nonlinear interaction is generally characterized in the frequency domain using scalar indicators derived from modulation sidebands, such as sideband amplitudes and modulation indices \cite{VanDenAbeele_2000,Klepka_2014,Pieczonka_2015,Pieczonka_2017}. Unlike harmonics, these sidebands are less sensitive to parasitic nonlinearities generated by the ultrasonic transducers or acquisition electronics. However, resolving them requires long ultrasonic signals, thereby limiting the temporal resolution required for imaging. Monochromatic implementations also require the pump and probe frequencies to be selected a priori, although those most effective for activating an unknown CAN defect are generally unknown. Broadband swept-sine excitations have therefore been proposed to explore a wider frequency range and improve the likelihood of activating a CAN effect \cite{Dziedziech_2017,Lan_2024,Ribay_2023}.

To preserve the temporal resolution required for imaging, Terzi et al.~\cite{Terzi_2021} replaced the long monochromatic probe with short broadband ultrasonic probes acquired at successive phases of the pump wave, thereby sampling different contact-interface configurations of the defect. Differential processing isolated the pump-induced contribution by subtracting from each probe the response averaged over the explored pump phases at the defect, thereby yielding ultrasonic modulation signatures. Terzi et al.~\cite{Terzi_2021} proposed a method to coherently recombine the modulation signatures before computing a single damage map with a beamforming algorithm. However, this coherent recombination requires knowledge of the modulation undergone by the probes in order to correct their relative polarity and preserve phase information. At the low pump frequency considered by Terzi et al., the vibration measured by one sensor was in phase with that at the defect location, allowing the pump phase at the defect to be inferred from the sensor measurement. This approach successfully localized a varying Hertzian contact using a single transmitter and multiple receivers on an aluminum plate.

For real contact defects under realistic operating conditions, ultrasonic modulation signatures may fall below the measurement-noise level, making a coherent combination of the modulation signatures essential. However, due to the potentially complex vibration pattern and the unknown defect location, the pump vibration at the defect is unknown and generally differs from that measured at the sensors. Its relationship with the induced probe modulation is also defect-dependent and potentially nonlinear. The processing therefore cannot rely on prior knowledge of either the local pump waveform or the modulation undergone by the probes.

In addition, for SHM applications, minimizing the instrumentation and mechanical disturbance introduced into the monitored structure is highly desirable. Ambient structural vibrations could then serve as a broadband pump, eliminating the need for a dedicated low-frequency actuator and yielding a pseudo-passive configuration in which only the ultrasonic probes are actively transmitted. In such cases, there would intrinsically be no synchronization between the pump and the different probes.

In a preliminary study, we demonstrated the feasibility of asynchronous multi-transmitter pump--probe imaging under monochromatic and random pump excitations~\cite{Goislot_2026}. The present work goes beyond this proof of concept by establishing a theoretical rank-one model of the differential matrix, providing a physical interpretation of its dominant singular vectors, and introducing a systematic framework for inter-transmitter resynchronization and singular-vector polarity correction, together with an indicator relating the consistency of the extracted modulation vectors to coherent imaging performance.

The paper is organized as follows: the experimental setup is  described in section \ref{sec:big_section_setup}, followed in section \ref{sec:theory} by the theoretical formulation of the proposed method, first for a single transmitter and then for multiple sequential transmitters under monochromatic and random pump excitations. Lastly, experimental results are presented for different defect locations and pump frequencies in section \ref{sec:big_section_results}.

\section{Experimental setup}
\label{sec:big_section_setup}
In the remainder of this work, a removable contact defect is introduced in order to assess the proposed method for different defect locations. The description of this defect is provided in the following section.

\subsection{Proposed contact defect}

\begin{figure}[htbp]
    \centering
   {\includegraphics[height=0.25\textheight]{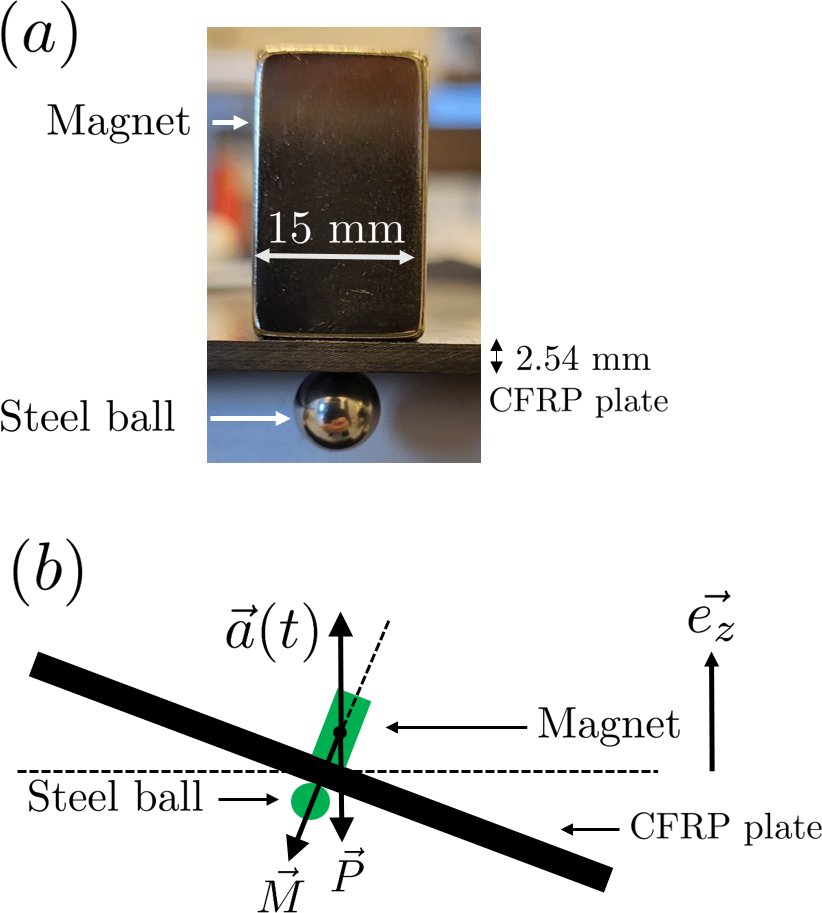}}
    \caption{(a) : Contact defect. (b) : Schematic of the different forces applied to the magnet.}
    \label{fig:artifical_defect}
\end{figure}

The defect consists of a magnet of mass \(m\) = 48 g and dimensions
\(10 \times 15 \times 25\) $mm^3$, held against one face  of the plate by a ferromagnetic ball positioned on the opposite face (Figure \ref{fig:artifical_defect}a). The ball is assumed
massless (its mass is negligible compared to that of the magnet), with a point-like contact area. The magnet is subjected to its weight \(\vec{P}\) and the magnetic attraction \(\vec{M}\) exerted by the ball  (Figure \ref{fig:artifical_defect}b). As the plate vibrates, the magnet undergoes an acceleration \(\vec{a}(t)\), resulting in a time-varying force
exerted on the plate:

\begin{equation}
    \vec{F}(t)=\vec{P}+\vec{M}-m\vec{a}(t).
\end{equation}

This work is restricted to a low-amplitude vibration regime to ensure
non-separating contact, such that the magnet remains in continuous contact with
the plate over its entire surface throughout the vibration cycle. Plate
curvature over the contact area is neglected, since the vibration wavelength is
assumed large compared with the magnet dimensions. The opposing surfaces are
therefore considered locally parallel. The defect is thus
considered as an interface between two perfectly contacting surfaces subjected to
a time-varying normal contact force. A theoretical formulation of the force exerted by this artificial defect was proposed in a preliminary work by Goislot et al. \cite{Goislot_2026}.

\subsection{Pump probe setup}
\label{sec:setup}
\begin{figure}[htbp]
    \centering
    \subfloat[\centering Pump Probe experimental setup (defect in position 1). ]{\includegraphics[height=0.17\textheight]{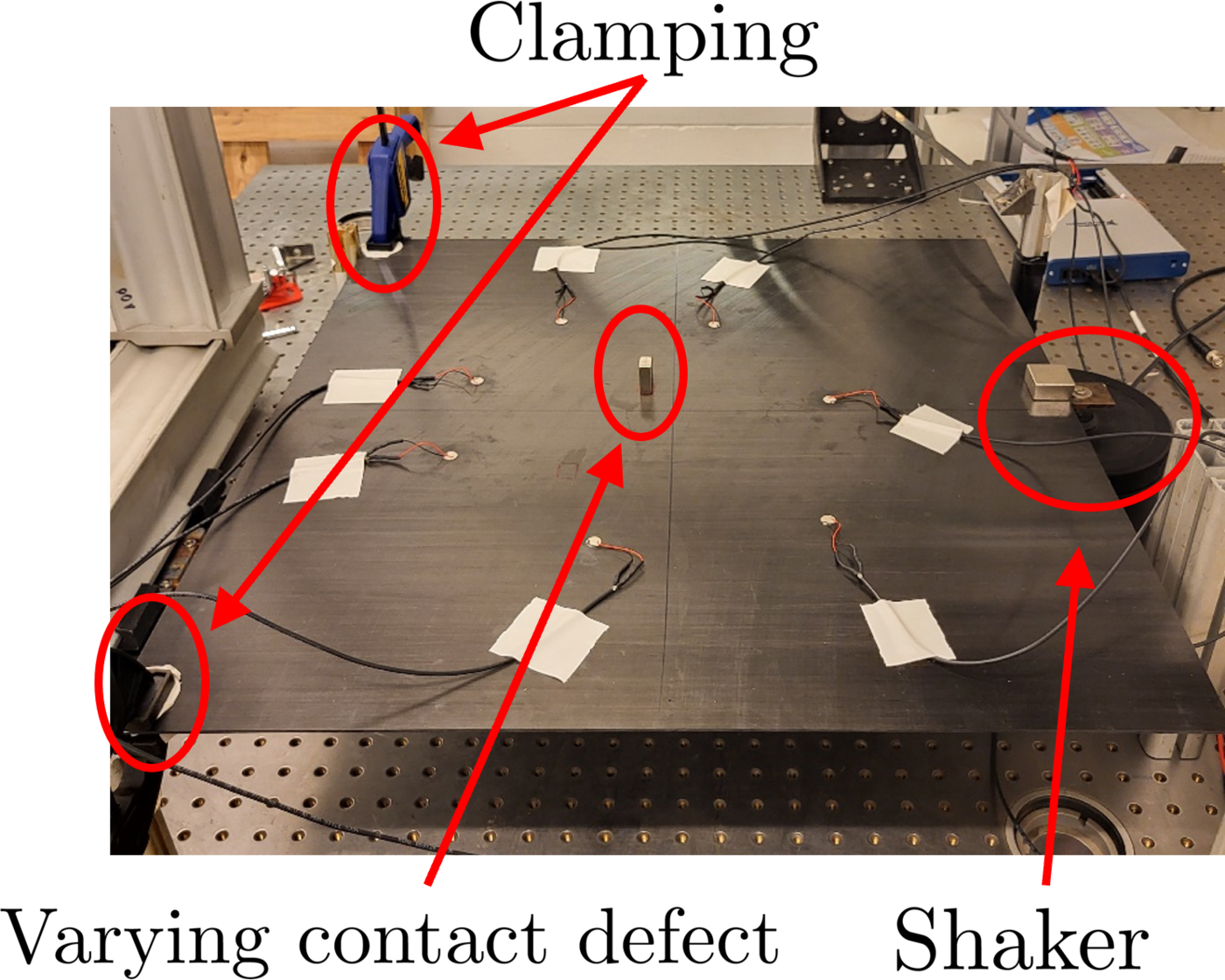}}
    \qquad
    \subfloat[\centering  Sensors and defect positions.]{\includegraphics[height=0.17\textheight]{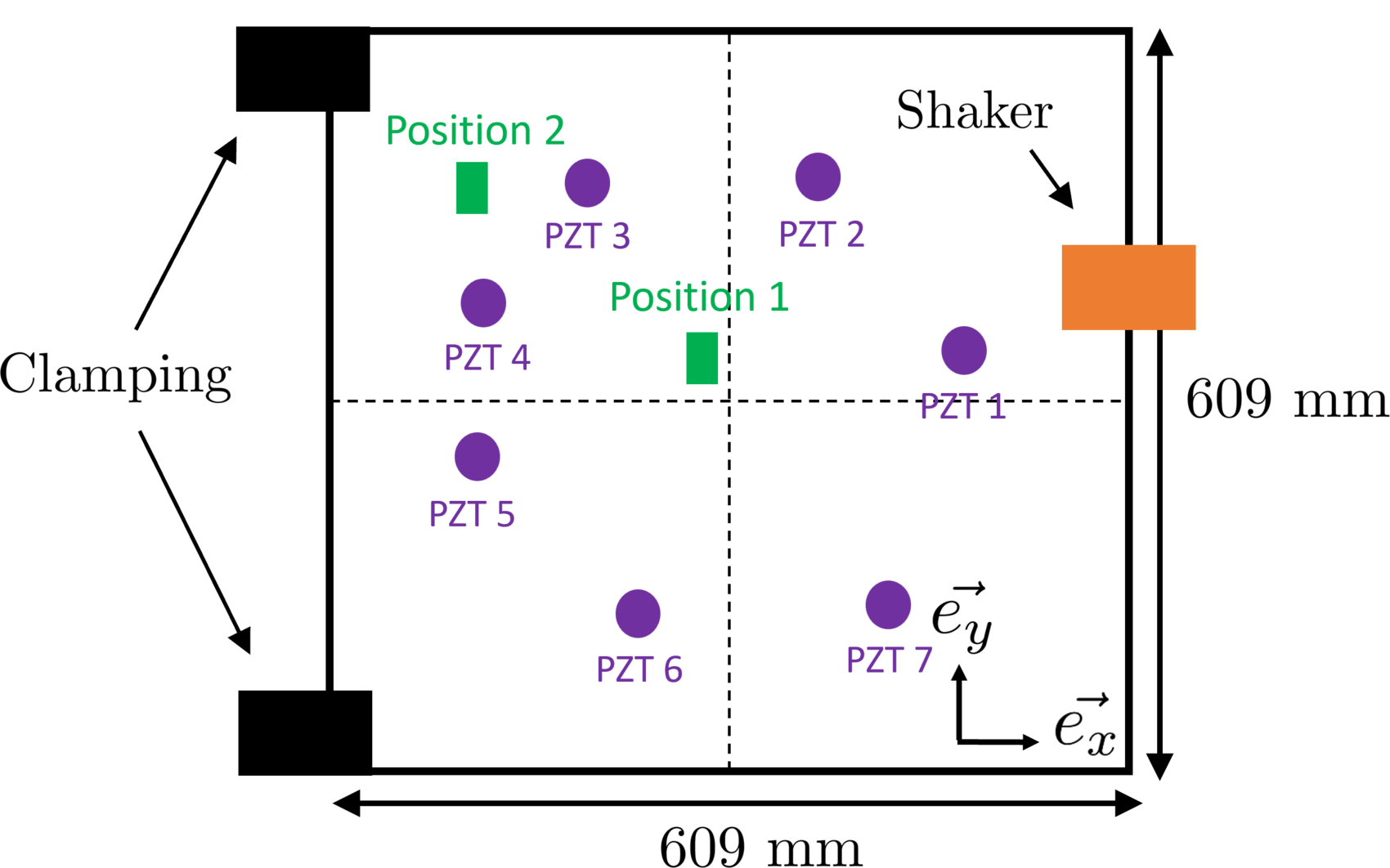}}
    \caption{ Experimental setup.}
    \label{fig:experimental_setup}
\end{figure}

The experimental configuration consists of an eight-ply CFRP plate 
with dimensions of $609 \times 609 \times 2.54\ \mathrm{mm}^3$ 
and a symmetric stacking sequence of $[0/45/90/-45]_s$. Seven thin circular piezoelectric transducers (PZTs), each \(10\ \mathrm{mm}\) in diameter, are bonded to one face of the plate in a non-regular spatial arrangement. We note $M =7$ the number of transducers. The plate is mechanically excited using a shaker (B\&K) and clamped at two locations on the opposite edge (Figure \ref{fig:experimental_setup}). Ultrasonic probing is performed using a three-cycle tone burst with a central frequency of \(50\ \mathrm{kHz}\). This excitation frequency is selected to preferentially generate the \(qA_0\) Lamb mode for the considered plate thickness and transducer dimensions, corresponding to a wavelength $\lambda$ ranging from  17 to 22 mm, depending on the propagation direction. This wavelength is of the same order as the characteristic dimensions of the magnet contact area, \(10 \times 15\ \mathrm{mm}^2\). The received signals are acquired using a PicoScope data-acquisition system with a 12-bit vertical resolution and a sampling frequency of \(4\ \mathrm{MHz}\).

\begin{figure}[htbp]
    \centering
   {\includegraphics[height=0.20\textheight]{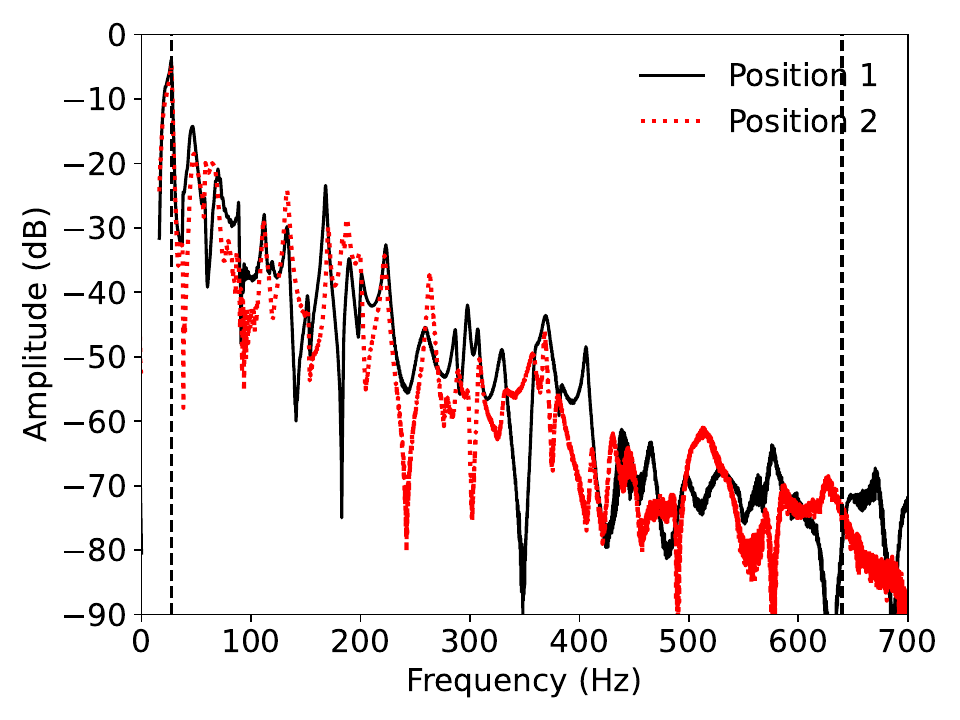}}
    \caption{Displacement frequency response functions (FRFs) of the CFRP plate measured at the two defect locations. Black dashed lines indicate the chosen monochromatic pump frequencies at 27 Hz and 640 Hz.}
    \label{fig:FRF}
\end{figure}

Two defect locations are investigated, one within the sensor network and the other outside it. The vibration frequency response functions measured by laser interferometry at these two locations are presented in Figure \ref{fig:FRF}. Three pump excitations are considered, including two monochromatic excitations at \(27\ \mathrm{Hz}\), \(640\ \mathrm{Hz}\), and a broadband random excitation spanning \(100\)--\(1000\ \mathrm{Hz}\), representative of the structural-vibration bandwidth typically encountered in aeronautical applications \cite{Prokopowicz,Winter_2018} . The \(27\ \mathrm{Hz}\) excitation corresponds to the resonance producing the largest vibration amplitude within the operating bandwidth of the shaker whereas \(640\ \mathrm{Hz}\) is selected as an arbitrary excitation frequency.

For each transmitter, \(K\) guided-wave probes are sequentially transmitted and
recorded by the remaining sensors in the array. The \(K\) probes are separated by a fixed time delay $\Delta$T, which is the same for all transmitters. For a monochromatic pump, it is chosen so as to sample the contact modulation
over one vibration cycle. Depending on the guided-wave reverberation time and pump
frequency, one or more pump periods may be skipped between successive transmissions
to prevent temporal overlap of the probes. The contact state is assumed to
remain quasi-static during the interaction between each probe and the defect.

\section{Amplitude modulation imaging using differential matrices: theory} 

\label{sec:theory}

\begin{figure}[htbp]
    \centering
    \subfloat[Probe matrix \(\boldsymbol{P}_{mn}\).]
    {\includegraphics[height=0.16\textheight]{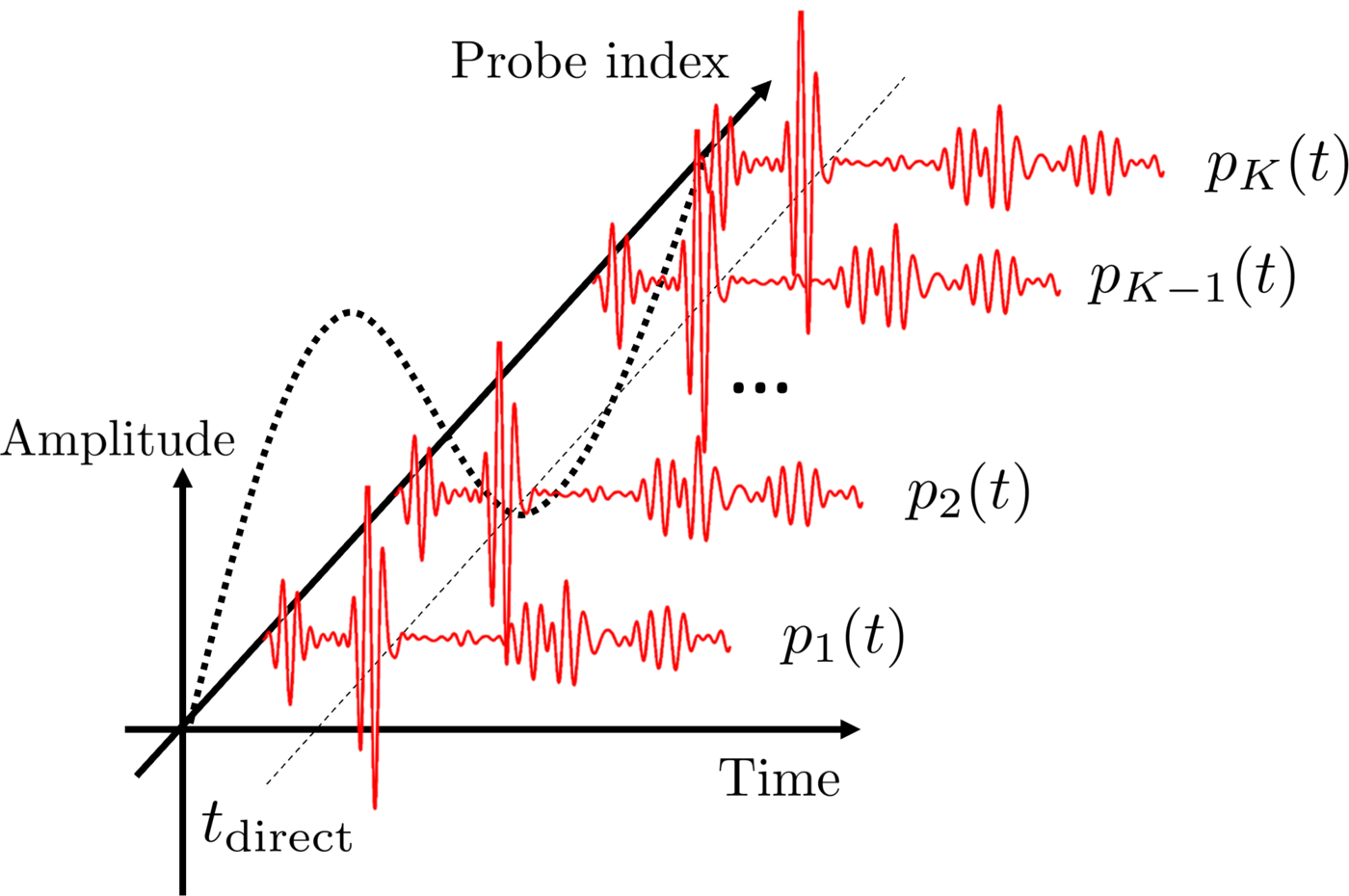}}
    \qquad
    \subfloat[Differential matrix \(\boldsymbol{D}_{mn}\).]
    {\includegraphics[height=0.16\textheight]{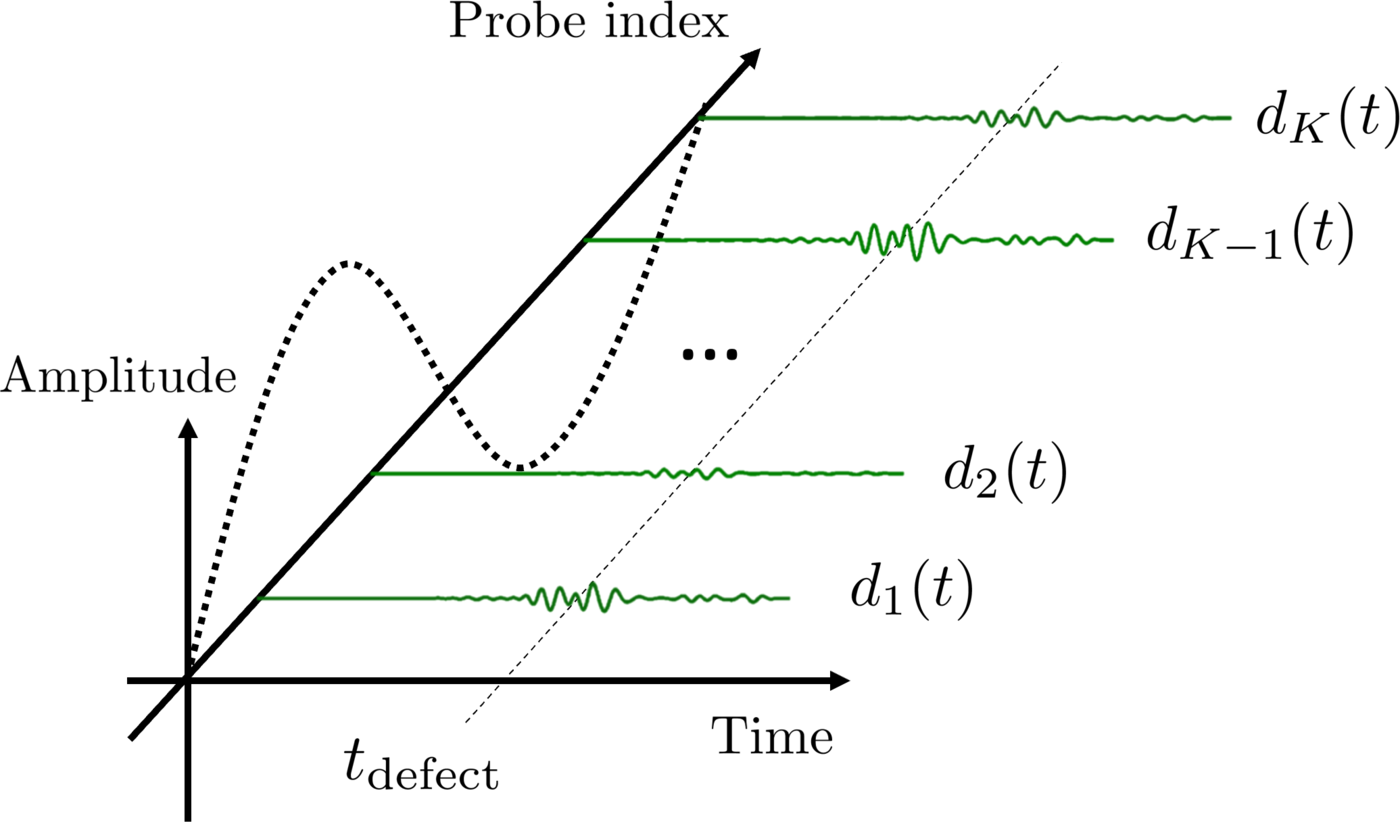}}
    \caption{Illustration of probe and differential matrices for a transmitter--receiver pair \((m,n)\).}
    \label{fig:probe_diff_matrix}
\end{figure}

For a given transmitter--receiver pair \((m,n)\), the \(K\) raw signals \(s_{mn}^{k}(t)\) are high-pass filtered to obtain the ultrasonic probe signals \(p_k(t)\), with probe index \(k\in\{1,\ldots,K\}\). The \((m,n)\) indices are omitted in this section for clarity. Sampled over \(N_t\) time points, these probe signals are stacked into the probe matrix \(\boldsymbol{P}_{mn}\in\mathbb{R}^{K\times N_t}\), whose rows correspond to successive pump phases at the defect (Figure \ref{fig:probe_diff_matrix}a). Following Terzi et al., the pump-dependent ultrasonic modulation is isolated by subtracting from each probe the mean probe signal over all pump phases. The resulting differential signals \(d_k(t)\) form the differential matrix \(\boldsymbol{D}_{mn}\in\mathbb{R}^{K\times N_t}\) (see Figure \ref{fig:probe_diff_matrix}b), with
\begin{equation}
    d_k(t)
    =
    p_k(t)-\frac{1}{K}\sum_{j=1}^{K}p_j(t).
\end{equation}

Each \(\boldsymbol{D}_{mn}\) matrix contains \(K\) ultrasonic modulation signatures that must be coherently combined into a single phase-preserving signal necessary for coherent imaging, without prior knowledge of either the local vibration at defect or its relationship to the resulting probe modulation. To achieve this, the probe modulation
process is first formulated for a single transmitter--receiver pair.

\subsection{Theoretical expression of a differential matrix}

\label{sec:theoritical}
 Let \(a(t)\) denote the transmitted ultrasound excitation signal and \(f_k(t)\) the defect scattering response at the
\(k\)-th pump phase at the defect. The effective Green's function associated with
propagation from the transmitter \(T\) to the defect \(D\) and subsequently to
the receiver \(R\) is defined as

\begin{equation}
    G(t)
    =
    G_{T\rightarrow D}(t)
    \circledast
    G_{D\rightarrow R}(t),
\end{equation}

\noindent
where \(G_{T\rightarrow D}(t)\) and \(G_{D\rightarrow R}(t)\) denote the
Green's functions governing propagation from the transmitter to the defect and
from the defect to the receiver, respectively. The corresponding probe signal
is

\begin{equation}
    p_k(t)
    =
    a(t)\circledast G(t)\circledast f_k(t).
\end{equation}

\noindent
The differential signal can therefore be expressed as

\begin{equation}
    d_k(t)
    =
    a(t)\circledast G(t)\circledast
    \left[f_k(t)-\bar{f}(t)\right],
\end{equation}

\noindent
where \(\bar{f}(t)\) denotes the defect scattering response averaged over the \(K\) pump phases at the defect. The pump-induced modulation of the defect scattering is assumed to be an amplitude modulation only and is written as

\begin{equation}
    f_k(t)-\bar{f}(t)
    =
    \delta A_k\,b(t),
\end{equation}

\noindent
where \(b(t)\) is an arbitrary scattering response and \(\delta A_k\) is the amplitude modulation at the \(k\)-th pump phase. Phase modulation is not considered here. It follows that

\begin{equation}
    d_k(t)
    =
    \delta A_k\,\widehat{d}(t),
\end{equation}

\noindent
with

\begin{equation}
    \widehat{d}(t)
    =
    G(t)\circledast a(t)\circledast b(t).
\end{equation}

\noindent
Introducing
\(\delta\boldsymbol{A}
=[\delta A_1,\ldots,\delta A_K]^\top
=\eta\boldsymbol{r}\),

\noindent
where
\(\eta=\|\delta\boldsymbol{A}\|\)
and
\(\|\boldsymbol{r}\|=1\),
the differential matrix $\boldsymbol{D}$ is  a rank one matrix :

\begin{equation}
    \boldsymbol{D}
    =
    \eta\,
    \boldsymbol{r}\,
    \boldsymbol{\widehat{d}}^{\top}.
\end{equation}

The modulation vector \(\boldsymbol{r}\) describes the normalized amplitude modulation across the \(K\) pump phases a the defect, \(\eta\) quantifies its overall amplitude, and the ultrasonic vector \(\boldsymbol{\widehat{d}}\) carries the scattering of the defect and ultrasonic propagation from the defect to the receiver shared accros all pump phases. This factorization allows the modulation process to be expressed as a wave radiated by the defect whose amplitude varies with the pump phase through a simple multiplicative factor. It is particularly convenient, as it separates the vibration-dependent amplitude modulation from the common scattering and propagation of the ultrasonic modulated waves.
Note that in the remainder of the paper, it is assumed that \(\delta A_k\) does not significantly vary with incident or observation direction, i.e. it does not depend on transmitter and receiver indexes \(n,m\). However, \(b(t)\) varies with those directions, as is usually the case in scattering of guided waves by a defect.

\subsection{SVD of a differential matrix}

A singular value decomposition (SVD) provides a natural means of identifying the rank-one modulation component within the experimental differential matrix. Let $\boldsymbol{D}^{\ast}$ denote the experimental differential matrix, including noise contributions. Its singular value decomposition can be written as: 

\begin{equation}
    \boldsymbol{D}^{\ast}
    =
    \sum_{j=1}^{\min(K,N_t)}
    \Sigma_j\,
    \boldsymbol{U}_j
    \boldsymbol{V}_j^\top.
\end{equation}

If the defect-induced modulation is the most energetic phenomena in the matrix $\boldsymbol{D}^{\ast}$,
the rank one differential matrix \(\boldsymbol{D}\) carrying the modulation  can be approximated by the leading singular component of $\boldsymbol{D}^{\ast}$:

\begin{equation}
    \boldsymbol{D}
    \approx
    \Sigma_1\,
    \boldsymbol{U}_1
    \boldsymbol{V}_1^\top.
\end{equation}

\noindent
Comparison with the theoretical model

\begin{equation}
    \boldsymbol{D}
    =
    \eta\,
    \boldsymbol{r}
    \boldsymbol{\widehat{d}}^\top
\end{equation}

\noindent
yields

\begin{equation}
    \eta \approx \Sigma_1,
    \qquad
    \boldsymbol{r} \approx \boldsymbol{U}_1,
    \qquad
    \boldsymbol{\widehat{d}} \approx \boldsymbol{V}_1.
\end{equation}

Provided that the signal and noise subspaces are orthogonal, this decomposition extracts an imaging-ready ultrasonic vector \(\boldsymbol{V}_1\) from the differential matrix \(\boldsymbol{D}\) without prior knowledge of the modulation undergone by the probes. However, the polarity of the extracted \(\boldsymbol{U}_1\) and \(\boldsymbol{V}_1\) vectors remains ambiguous because singular vectors are defined only up to a simultaneous sign reversal:

\begin{equation}
    \Sigma_j
    \boldsymbol{U}_j
    \boldsymbol{V}_j^\top
    =
    \Sigma_j
    (-\boldsymbol{U}_j)
    (-\boldsymbol{V}_j)^\top.
\end{equation}

Therefore, the sign ambiguity is resolved by comparing the modulation vectors \(\boldsymbol{U}_1\) obtained for the different receivers and correcting inconsistent polarities. This polarity correction makes use of the previously mentionned assumption that the defect-induced modulation \(\delta A_k\) is not strongly anisotropic, such that the modulation vectors remain sufficiently similar for reliable comparison. The contact defect is then localized by applying a beamforming algorithm accounting for dispersion, phase skewing and amplitude focusing in anisotropic plates (as developed for linear ultrasound imaging in a previous work \cite{Goislot2025}) to the polarity-corrected ultrasonic vectors.

\subsection{Multi transmitter configuration} 
To exploit the full information provided by the sensor array, the method is extended to an asynchronous sequential multi-transmitter configuration, in the sense that the first probe is sent without knowning the phase of the pump at the defect. In this formulation, the modulation and ultrasonic singular vectors extracted from the differential matrix \(\boldsymbol{D}_{mn}\), computed from the probe matrix \(\boldsymbol{P}_{mn}\), are denoted \(\boldsymbol{U}_{mn}^{1}\) and \(\boldsymbol{V}_{mn}^{1}\), respectively, where \(m\) and \(n\) are the transmitter and receiver indices.   Since each transmitter is activated independently of the unknown pump phase at the defect, identical probe indices \(k\) may correspond to different pump phases for different transmitters. Consequently, polarity differences between the extracted \(\boldsymbol{U}^1_{mn}\) (resp. the \(\boldsymbol{V}^1_{mn}\)) vectors may result either from the fact that probe excitations for different transmitters  started with different unknow pump phases or from the intrinsic sign ambiguity of the SVD. Resynchronization between transmitters is therefore
required before applying the SVD, and is described hereafter.

\subsubsection{Case of a monochromatic pump}\mbox{}\\

The asynchronous acquisitions are transformed into an equivalent configuration
with a common initial pump phase using the low-frequency component measured by the PZT sensors. This procedure is restricted to stationary pump excitations, whether free or forced, and is not applicable to transient vibration regimes. Under the quasi-static assumption, the pump amplitude at the location of a given receiver \(n\) following the probe excitation by transmitter \(m\) and measured during the
\(k\)-th probe acquisition is estimated with the DC component of the
raw signals $s_{mn}^{k}(t)$, and noted \(\mathrm{LF}_{mn}(k)\).

 In addition, because the same \(\Delta T\) separates the \(K\) probes for each activated transmitter, and because the pump is continuous and periodic, all \(\mathrm{LF}_{mn}(k)\) are the same periodic function of $k$. The asynchronous configuration implies that for any pair \((m,n)\) and a reference transmitter  \(m_0\) , \(\mathrm{LF}_{m_0n}(k)\) and \(\mathrm{LF}_{mn}(k)\) differ by a transmitter dependant phase shift noted \(\delta_m\).

\noindent

The low-frequency and differential
signals are then resynchronized by reindexing:

\begin{equation}
    \widetilde{\mathrm{LF}}_{mn}(k)
    =
    \mathrm{LF}_{mn}(k+\delta_m),
    \qquad
    \widetilde{d}_{mn}^{k}(t)
    =
    d_{mn}^{k+\delta_m}(t).
\end{equation}

Note that the steady-state regime of the periodic vibration allows to use the same $\delta_m$ to resynchronize  \(\widetilde{d}_{mn}^{k}(t)\).
The effect of such resynchronization will be illustrated later in the Results section, see Figure \ref{fig:resynchro}. 

Let \(\widetilde{\boldsymbol{U}}_{mn}^{1}\) and
\(\widetilde{\boldsymbol{V}}_{mn}^{1}\) denote the dominant singular vectors
of the resynchronized differential matrix , associated with the singular value
\(\Sigma_{mn}^{1}\). The polarity inconsistency is identified from the sign of
the scalar product between \(\widetilde{\boldsymbol{U}}_{mn}^{1}\) and the
reference modulation vector \(\widetilde{\boldsymbol{U}}_{m_0n_0}^{1}\):

\begin{equation}
    CS_{mn}
    =
    \operatorname{sign}
    \left(
        \sum_k
        \widetilde{U}_{m_0n_0}^{1}(k) \cdot
        \widetilde{U}_{mn}^{1}(k)
    \right).
\end{equation}

To assess the respective effects of transmitter resynchronization and polarity
correction, three sets of  signals are considered. The
unprocessed signals are defined as ${V}_{mn}^{1}(t)$ and 
$\widetilde{{V}}\vphantom{\mathcal{V}}_{mn}^{1}(t) $ after resynchronisation.
\noindent
Applying the polarity correction finally yields
\begin{equation}
\widetilde{\widetilde{{V}}}\vphantom{\mathcal{V}}_{mn}^{1}(t)
=
 CS_{mn}\cdot \widetilde{V}\vphantom{V}_{mn}^{1}(t).
\end{equation}

\subsubsection{Case of a random pump}\mbox{}\\

Under random pump excitation, the absence of vibration periodicity prevents the application of the same resynchronization accross all transmitters as presented previously. However, for a given transmitter \(m\), the
signals recorded by the different receivers correspond to the same pump phases at the defect location
and therefore the amplitude scattered by the defect undergoes the same modulation. The SVD sign ambiguity can
thus be corrected relative to a reference receiver \(n_0\) using

\begin{equation}
    CS^{*}_{mn}
    =
    \operatorname{sign}
    \left(
        \sum_k
        U_{mn_0}^{1}(k)\, \cdot
        U_{mn}^{1}(k)
    \right).
\end{equation}

\noindent
The corresponding polarity-corrected right singular vector is

\begin{equation}
    V_{mn}^{*1}(t)
    =
    CS^{*}_{mn}\, \cdot
    V_{mn}^{1}(t).
\end{equation}

This correction ensures polarity consistency among the receivers associated
with a given transmitter, but not between different transmitters. Since random
pumping prevents reliable inter-transmitter alignment, all possible
transmitter-wise polarity corrections are explored. For \(M\) transmitters,
the global sign invariance yields \(2^{M-1}\) distinct sequences of length \(M\) consisting of \(+1\) or \(-1\), represented
by vectors denoted \(\boldsymbol{S}^{\ell}\), with
\(\ell \in \{ 1,\ldots,2^{M-1} \}\). The corresponding amplitude-weighted right singular vectors are

\begin{equation}
    \widetilde{{V}}_{mn}^{\ell}(t)
    =
    \Sigma_{mn}^{1}\ \cdot V_{mn}^{*1}(t)\ \cdot S_{m}^{\ell}.
\end{equation}

\noindent
A damage map \(\mathcal{I}^{\ell}(x,y)\) is computed for each sign combination. Its pseudo-contrast is defined as
\begin{equation}
C^\ell=
\frac{\max_{x,y}\mathcal{I}^{\ell}(x,y)}
{\operatorname{mean}_{x,y}\mathcal{I}^{\ell}(x,y)}.
\end{equation}
The normalization by the mean image amplitude penalizes spatially distributed energy, such that a high isolated amplitude in an otherwise poorly focused image does not necessarily yield a high pseudo-contrast. The final image is selected by maximizing \(C^\ell\).

Note that without the SVD-based technique proposed in this paper, a similar approach for searching the optimal sign compensations for coherent imaging could be used, based solely on all the differential signals (as was proposed by Terzi et al.~\cite{Terzi_2022_PhD} for single-transmitter acquisition).
In a multi-transmitter configuration, \(2^{KM-1}\) sign corrections would need to be tested before summing the amplitude-modulation signals over the \(K\) probes and all transmitter--receiver pairs. The SVD approach extracts the relevant information contained in the \(K\) probe signals and effectively removes the probe dimension, reducing the \(K\) measurements associated with the different pump phases at the defect to a single representative vector. Consequently, without the SVD-based approach, for the configuration considered in this paper with seven transmitters and 1000 probes, \(2^{6999}\) coherent images would have to be computed and compared to identify the optimal sign combination, which is clearly infeasible. In contrast, the proposed SVD-based method reduces the search to the transmitter dimension only, so that just \(2^6=64\) coherent images need to be computed to determine the optimal combination.

\section{Results}
\label{sec:big_section_results}

In this section, the post-processing approach presented in section \ref{sec:theory} is applied to experimental data with an artificial defect on a composite plate, first using a monochromatic pump and then using a random pump.

\subsection{Monochromatic pump} 
\label{sec:result_monochromatic}

\begin{figure}[htbp]
    \centering
   {\includegraphics[height=0.35\textheight]{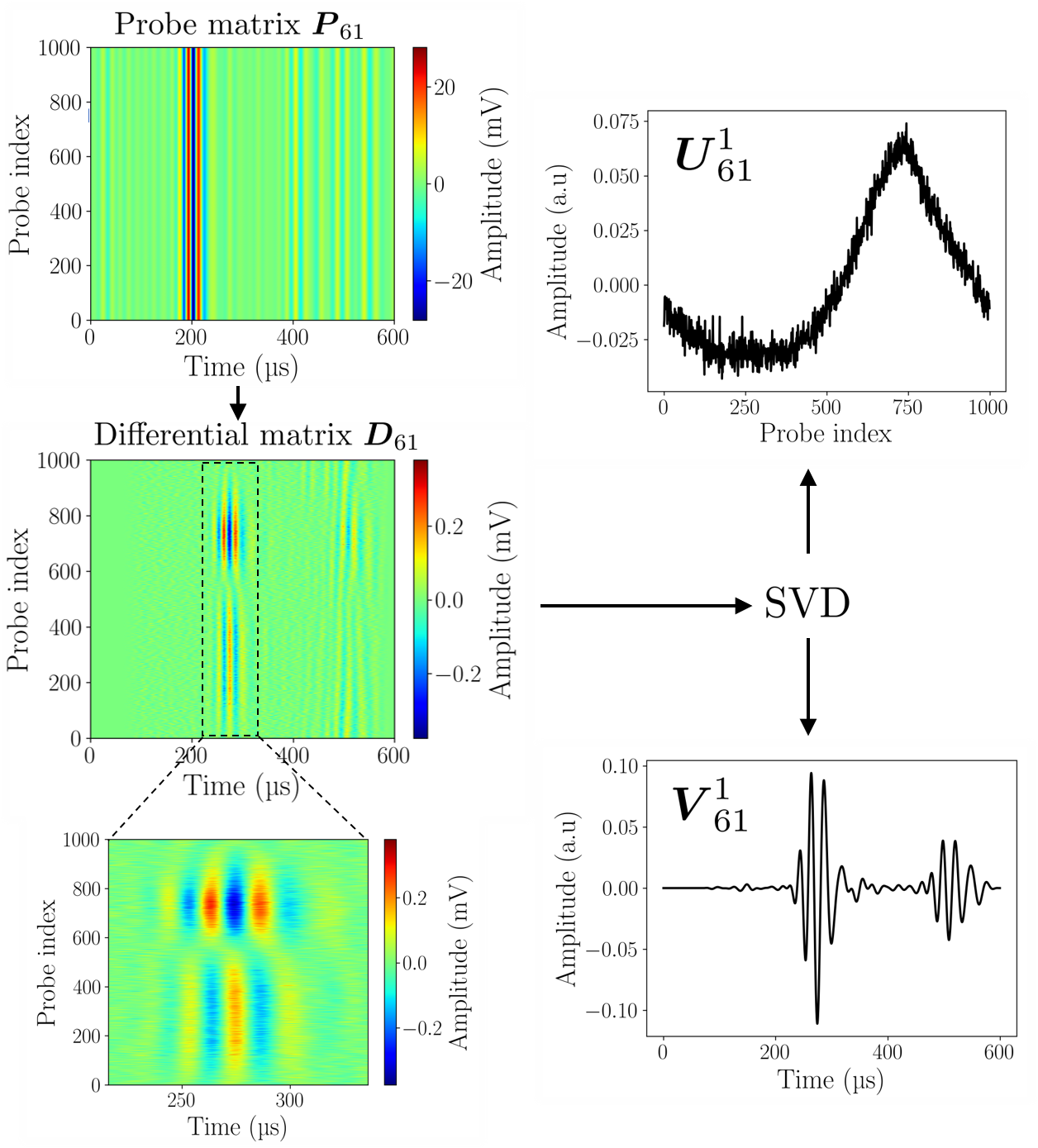}}
    \caption{Extraction of the modulation vector \(\boldsymbol{U}_{61}^{1}\) and the ultrasonic vector \(\boldsymbol{V}_{61}^{1}\) from the differential matrix \(\boldsymbol{D}_{61}\), corresponding to transmitter \(m=6\) and receiver \(n=1\), for a \(640\ \mathrm{Hz}\) pump excitation and the defect at position 1. }
    \label{fig:difference_matrix_example}
\end{figure}

To illustrate the concepts introduced above, Figure \ref{fig:difference_matrix_example} presents the probe matrix \(\boldsymbol{P}_{61}\), measured for transmitter 6 and receiver 1 under a \(640\ \mathrm{Hz}\) pump excitation. The matrix contains \(K=1000\) probes sampling one pump period. No modulation is directly visible in \(\boldsymbol{P}_{61}\), whereas the corresponding differential matrix \(\boldsymbol{D}_{61}\) reveals a modulated contribution after the direct-wave arrival.

A closer inspection shows that the differential signals for probe indexes \(0\)--\(500\) are approximately phase-opposed to those for indexes \(500\)--\(1000\). This behavior follows directly from the differential construction, since modulated probes with amplitudes below the mean produce differential signals of opposite polarity to those with amplitudes above the mean. Their combination into a single temporal waveform suitable for coherent imaging is therefore non-trivial, since a direct summation would cancel out for an approximately sinusoidal modulation, whereas using a single differential signal would be too sensitive to noise, as the differential signals are not averaged quantities.

The benefit of the SVD is therefore illustrated. By exploiting the expected rank-one structure of the differential matrix, the singular vectors associated with the largest singular value separate the pump-modulation, described by \(\boldsymbol{U}^1_{61}\), from the ultrasonic propagation of the modulated probes, described by \(\boldsymbol{V}^1_{61}\).

\subsubsection{Resynchronisation between transmitters and sign ambiguite correction}  \mbox{}\\

\begin{figure}[htbp]
    \centering
   {\includegraphics[height=0.29\textheight]{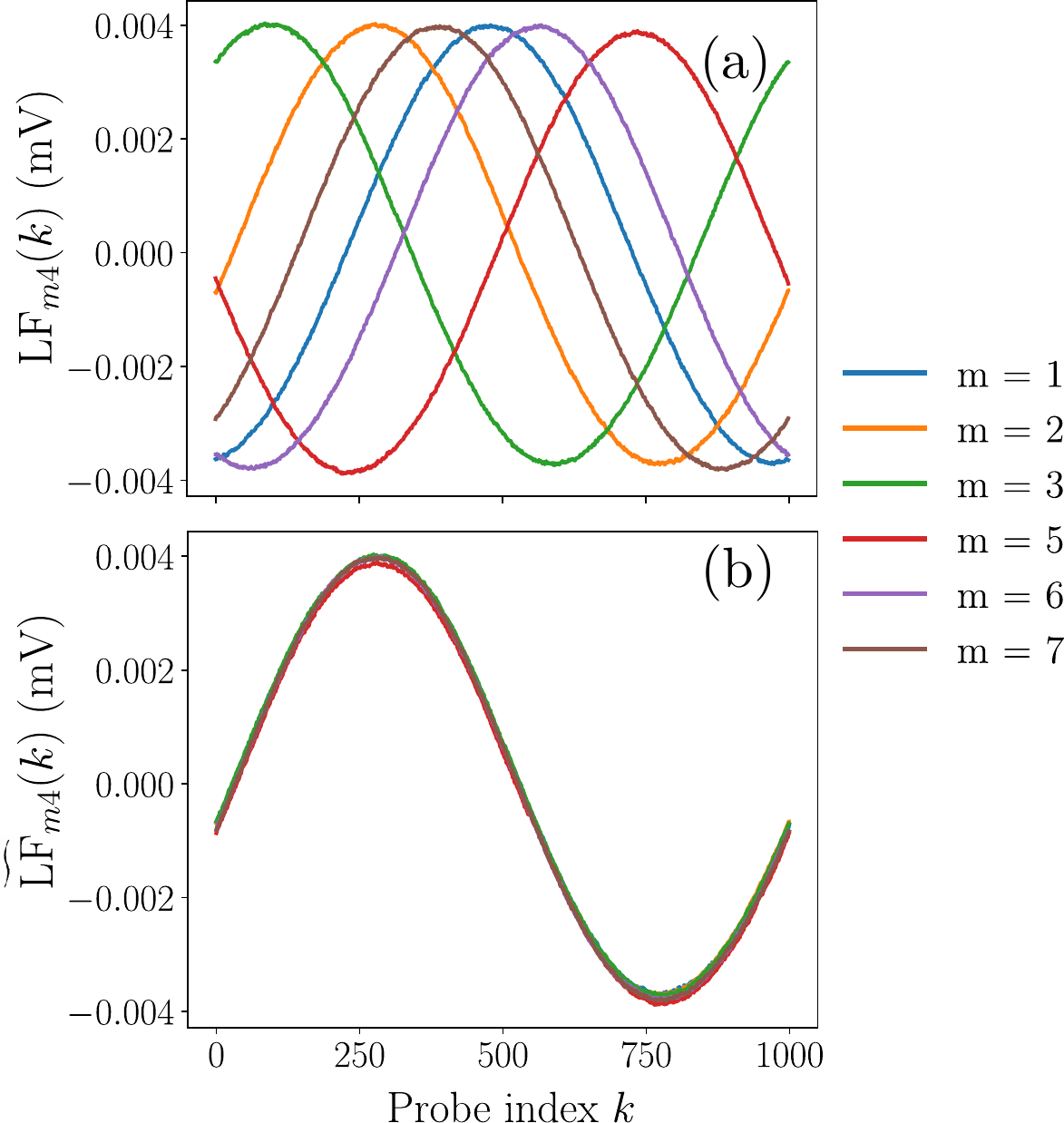}}
    \caption{Inter-transmitter resynchronization procedure for monochromatic stationary pump excitation, illustrated with the 640Hz pump excitation using the different low-frequency signals reconstructed from the DC component measured by receiver \(n=4\) at each pump phase for the sequential emissions associated with the different transmitters \(m\). (a) : Without resynchronization. (b) : With resynchronization. } 
    \label{fig:resynchro}
\end{figure}

Before presenting the imaging results, the transmitter-resynchronization procedure and the SVD sign ambiguity are illustrated for the \(640\ \mathrm{Hz}\)
pump experiment. Figure~\ref{fig:resynchro}a shows the low-frequency
vibration estimated from the DC component measured by receiver 4 for the different transmitters, highlighting their asynchronous acquisition. Figure~\ref{fig:resynchro}b shows the same signals after post-processing resynchronization.

\begin{figure}[htbp]
    \centering
   {\includegraphics[height=0.38\textheight]{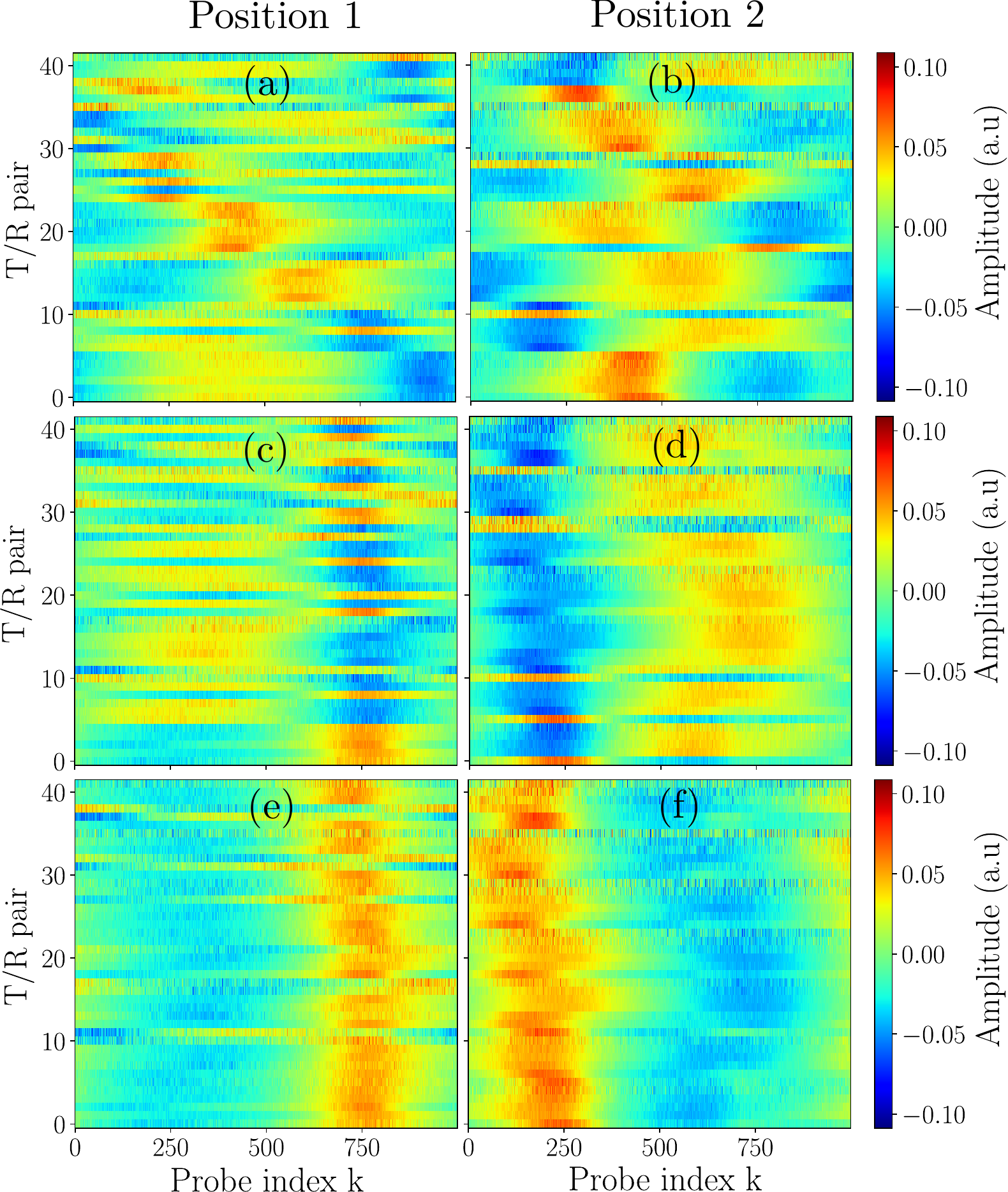}}
    \caption{Resynchronization and polarity correction illustrated on the modulation vectors with the \(42\) transmitter--receiver pairs for the \(640\ \mathrm{Hz}\) pump excitation. (a) : \(\boldsymbol{U}_{mn}^{1}\), position 1. (b) : \(\boldsymbol{U}_{mn}^{1}\), position 2. (c) : \(\widetilde{\boldsymbol{U}}\vphantom{\boldsymbol{U}}_{mn}^{1}\), position 1. (d) : \(\widetilde{\boldsymbol{U}}\vphantom{\boldsymbol{U}}_{mn}^{1}\), position 2. (e) : \(\widetilde{\widetilde{\boldsymbol{U}}}\vphantom{\boldsymbol{U}}_{mn}^{1}\), position 1. (f) : \(\widetilde{\widetilde{\boldsymbol{U}}}\vphantom{\boldsymbol{U}}_{mn}^{1}\), position 2.}
    \label{fig:resynchro_u1_640}
\end{figure}

The effect of transmitter resynchronization is further illustrated for the \(640\ \mathrm{Hz}\) pump experiment using the modulation vectors \(\boldsymbol{U}_{mn}^{1}\). The \(42\) vectors obtained for all transmitter--receiver pairs are shown before resynchronization for the two defect locations in Figure~\ref{fig:resynchro_u1_640}a and Figure~\ref{fig:resynchro_u1_640}b. Indices \(0\)--\(5\) correspond to transmission by PZT 1 and reception by the remaining PZTs, indices \(6\)--\(11\) to transmission by PZT 2, and so forth. For a given transmitter, the vectors exhibit the same phase evolution up to a polarity ambiguity, whereas no phase consistency is observed between different transmitters. 

After resynchronization, the vectors \(\widetilde{\boldsymbol{U}}\vphantom{\boldsymbol{U}}_{mn}^{1}\) are phase-aligned up to a polarity ambiguity, as shown in Figures \ref{fig:resynchro_u1_640}(c) and (d). This ambiguity is subsequently corrected, with the resulting vectors \(\widetilde{\widetilde{\boldsymbol{U}}}\vphantom{\boldsymbol{U}}_{mn}^{1}\) presented in Figures \ref{fig:resynchro_u1_640}(e) and (f). Their close agreement in shape further supports the assumption of an approximately isotropic defect-induced modulation. However, the \(\boldsymbol{U}_{mn}^{1}\) vectors are not perfectly sinusoidal, indicating a nonlinear relationship between the vibration applied to the defect and the amplitude modulation undergone by the ultrasonic probes. This phenomenon is beyond the scope of the present paper.

In the ideal case, after resynchronization, according to the theoretical expression given in the section \ref{sec:theoritical} all \(\boldsymbol{U}_{mn}^{1}\) (which correspond to the relative amplitude modulation of the scattered wave by the defect) would be identical. As mentionned above, in practise, they are very similar, see Figure \ref{fig:resynchro_u1_640}. In addition, when applying the backpropagation beamforming algorithm, all ultrasonic vectors \(\boldsymbol{V}_{mn}^{1}\) are expected to display the same polarity at time t=0 after backpropagation towards the defect location, thus allowing an efficient coherent summation essential for coherent imaging.  Deviation from this ideal case can stem from imperfect resynchronization or from deviation from the underlying hypothesis of the model, that assumed in particular that the modulation \(\delta A_k\) is independant of the scattering direction. Here, we aim to quantify the deviation from this ideal case before applying the beamforming imaging algorithm. A relevant indicator accounting for both phase shifts and shape mismatches is the dot product, for which perfectly in-phase and identical normalized vectors yield a value of \(1\). We therefore compute the dot product between a reference modulation vector \(\boldsymbol{U}_{12}^{1}\) and all \(\boldsymbol{U}_{mn}^{1}\) modulation vectors.

\begin{equation}
\rho_{mn}
=
\left(\boldsymbol{U}_{12}^{1}\right)^{\top}\cdot
\boldsymbol{U}_{mn}^{1}.
\end{equation}

\noindent
and, for the resynchronized case,

\begin{equation}
\widetilde{\rho}_{mn}
=
\left(\widetilde{\boldsymbol{U}}\vphantom{\boldsymbol{U}}_{12}^{1}\right)^{\top}\cdot
\widetilde{\boldsymbol{U}}\vphantom{\boldsymbol{U}}_{mn}^{1}.
\end{equation}

\begin{figure*}[t]
    \centering
   {\includegraphics[height=0.33\textheight]{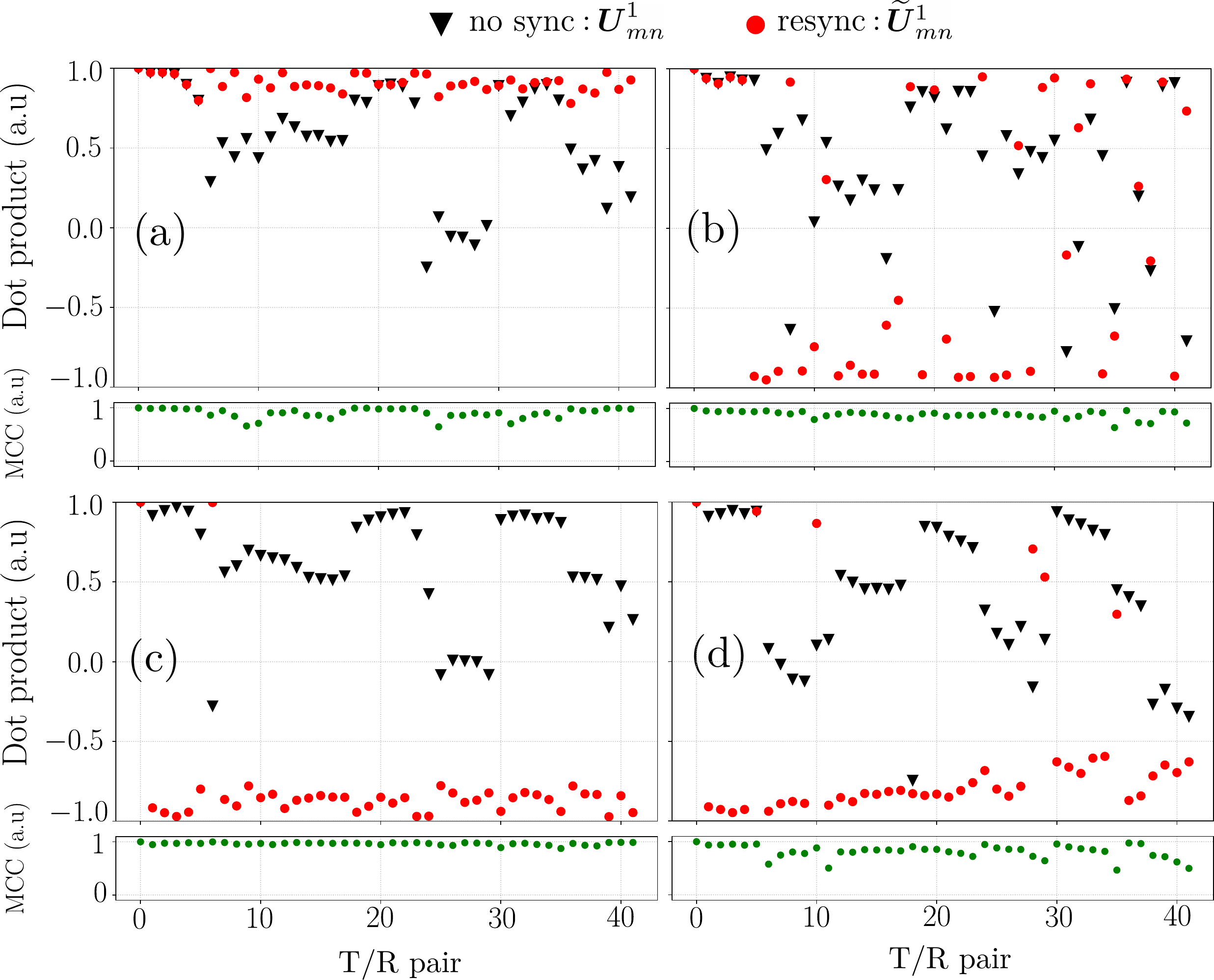}}
    \caption{Dot products \(\rho_{mn}\) for the unsynchronized case (black triangles), and \(  \widetilde{\rho}_{mn}\) for the resynchronized case (big red dots). The maximum cross-correlation (MCC) between \(\boldsymbol{U}_{12}^{1}\) and \(\boldsymbol{U}_{mn}^{1}\) is shown in small green dots. (a) \(27\ \mathrm{Hz}\), position 1. (b) \(640\ \mathrm{Hz}\), position 1. (c) \(27\ \mathrm{Hz}\), position 2. (d) \(640\ \mathrm{Hz}\), position 2.}
    \label{fig:singular_vector_dot_products}
\end{figure*}

Figure~\ref{fig:singular_vector_dot_products} presents these dot products
before and after resynchronization for both pump frequencies. The maximum
correlation coefficient (MCC) with the reference vector is also reported as an
indicator of shape similarity. 
The consistently high MCC values also indicate that the modulation-vector shapes remain very similar across transmitter-receiver pairs, such that the conclusions are not expected to depend strongly on the particular choice of the reference vector. Transmitter resynchronization substantially increases the
magnitude of the scalar products toward \(1\) or \(-1\), confirming its
effectiveness in restoring phase consistency. 

The median scalar product over all transmitter--receiver pairs is then used as a global indicator of phase and polarity consistency over the sensor array,

\begin{equation}
\rho_{\mathrm{med}}
=
\operatorname{median}_{m,n}\left(\rho_{mn}\right).
\end{equation}

\noindent
The same definition is applied to the resynchronized and polarity-corrected cases, yielding \(\widetilde{\rho}_{\mathrm{med}}\) and \(\widetilde{\widetilde{\rho}}_{\mathrm{med}}\), respectively. This indicator will help analyze the coherent imaging results in section \ref{sec:imaging}. Indeed, a value close to \(1\) indicates that most modulation vectors \(\boldsymbol{U}_{mn}^{1}\) are aligned with the reference and have the same polarity, whereas a value close to \(-1\) indicates that most vectors are phase-opposed to the reference. A value close to zero indicates either poor resynchronization or a nearly balanced distribution of vectors with identical and opposite polarities, corresponding to the least favorable configuration for coherent imaging using the beamforming algorithm, as contributions from all transmitter/receiver pairs would thus be more likely to cancel out. The resulting values are reported in Table~\ref{tab:tab_med} for both pump frequencies and the three proposed processing. The relationship between the median scalar product and the distributions of the modulation singular vectors shown in Figure \ref{fig:resynchro_u1_640} is directly apparent.

\renewcommand{\arraystretch}{1.2}
\begin{table}[htbp]
\centering
\small
\begin{tabular}{c|ccc|ccc}
\toprule
\textbf{Frequency}
& \multicolumn{3}{c|}{\textbf{Position 1}}
& \multicolumn{3}{c}{\textbf{Position 2}} \\
& \(\rho_{\mathrm{med}}\)
& \(\widetilde{\rho}\vphantom{\rho}_{\mathrm{med}}\)
& \(\widetilde{\widetilde{\rho}}\vphantom{\rho}_{\mathrm{med}}\)
& \(\rho_{\mathrm{med}}\)
& \(\widetilde{\rho}\vphantom{\rho}_{\mathrm{med}}\)
& \(\widetilde{\widetilde{\rho}}\vphantom{\rho}_{\mathrm{med}}\) \\
\midrule
27 Hz
& 0.58 & 0.90 & 0.90
& 0.64 & -0.85 & 0.86 \\
640 Hz
& 0.52 & -0.33 & 0.91
& 0.45 & 0.81 & 0.83 \\
\bottomrule
\end{tabular}
\caption{Median dot products over all transmitter--receiver pairs with the reference modulation vector for the three processing configurations.}
\label{tab:tab_med}
\end{table}

\subsubsection{Imaging results} \mbox{}\\
\label{sec:imaging}

\begin{figure}[htbp]
    \centering
    \includegraphics[height=0.30\textheight]{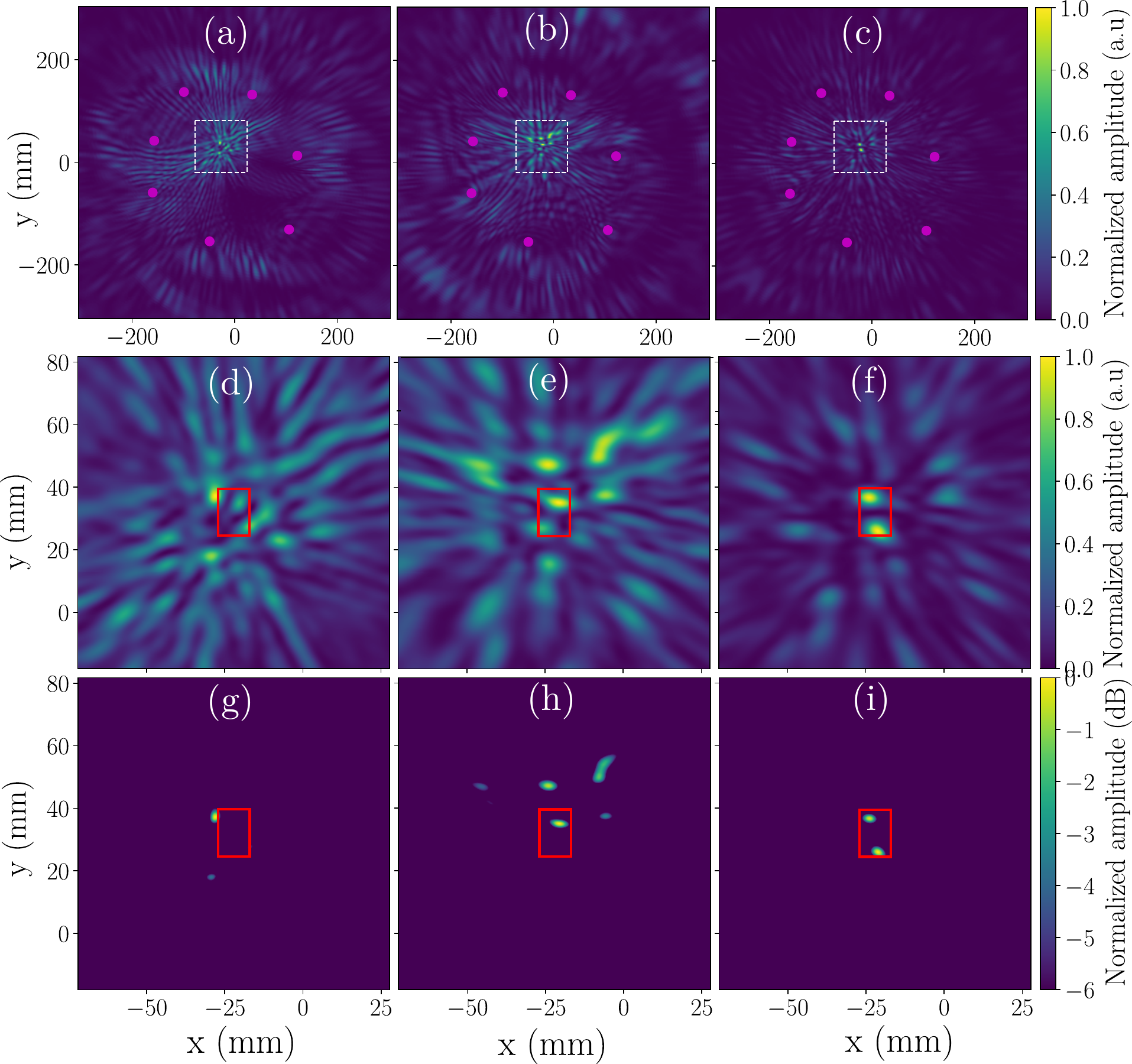}
    \caption{Imaging results for the defect at position 1 under a \(640\ \mathrm{Hz}\) pump excitation. (a) Imaging using \(\boldsymbol{V}_{mn}^{1}\). (b) Imaging using \(\widetilde{\boldsymbol{V}}\vphantom{\boldsymbol{V}}_{mn}^{1}\). (c) Imaging using \(\widetilde{\widetilde{\boldsymbol{V}}}\vphantom{\boldsymbol{V}}_{mn}^{1}\). (d)--(f) Corresponding zoomed views for \(\boldsymbol{V}_{mn}^{1}\), \(\widetilde{\boldsymbol{V}}\vphantom{\boldsymbol{V}}_{mn}^{1}\), and \(\widetilde{\widetilde{\boldsymbol{V}}}\vphantom{\boldsymbol{V}}_{mn}^{1}\), respectively. (g)--(i) Corresponding \(-6\ \mathrm{dB}\) zoomed views.}
    \label{fig:imaging_position_1}
\end{figure}

\begin{figure}[htbp]
    \centering
   {\includegraphics[height=0.30\textheight]{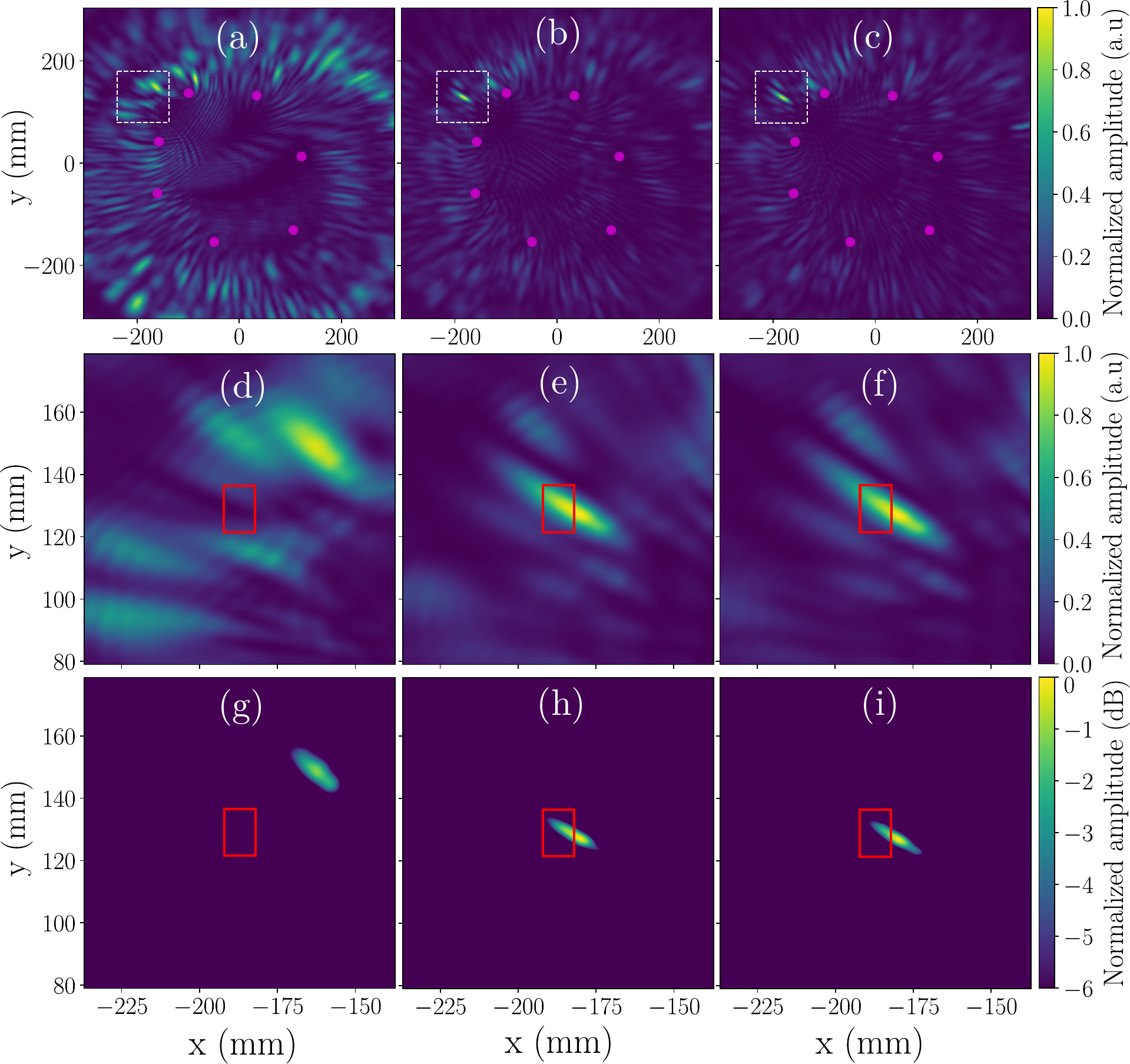}}
    \caption{Imaging results for the defect at position 2 under a \(640\ \mathrm{Hz}\) pump excitation. (a) Imaging using \(\boldsymbol{V}_{mn}^{1}\). (b) Imaging using \(\widetilde{\boldsymbol{V}}\vphantom{\boldsymbol{V}}_{mn}^{1}\). (c) Imaging using \(\widetilde{\widetilde{\boldsymbol{V}}}\vphantom{\boldsymbol{V}}_{mn}^{1}\). (d)--(f) Corresponding zoomed views for \(\boldsymbol{V}_{mn}^{1}\), \(\widetilde{\boldsymbol{V}}\vphantom{\boldsymbol{V}}_{mn}^{1}\), and \(\widetilde{\widetilde{\boldsymbol{V}}}\vphantom{\boldsymbol{V}}_{mn}^{1}\), respectively. (g)--(i) Corresponding \(-6\ \mathrm{dB}\) zoomed views.}
    \label{fig:imaging_position_2}
\end{figure}

The imaging results obtained for the \(640\ \mathrm{Hz}\) pump experiment for the two defect locations are presented in Figures \ref{fig:imaging_position_1} and \ref{fig:imaging_position_2}. For the first defect location, the defect is localized for all three processing configurations. However, the image quality, quantified through the contrast reported in Table~\ref{tab:contrast_v0_versions} and the secondary-lobe dynamic range reported in Table~\ref{tab:sl_v0_versions} increases significantly when applying the appropriate resynchronization and sign corrections, which is in good agreement with the median dot product reported in Table~\ref{tab:tab_med}. In particular, resynchronization brings the median dot product closer to zero, reflecting an unfavorable distribution of the SVD sign ambiguity and a corresponding degradation of image quality. Polarity correction resolves this ambiguity, leading to a large increase in the median dot product and a corresponding improvement in image contrast and dynamic. 

For the second defect location with the 640Hz pump, the defect is localized except when using the unprocessed \(\boldsymbol{V}_{mn}^{1}\) ultrasonic  vectors. Resynchronization substantially increases the median dot product and enables defect localization. In this case, the distribution of the SVD sign ambiguity is more favorable, such that polarity correction provides only a limited additional improvement. This is reflected by the slight increase in contrast and the slight reduction in the secondary-lobe amplitude.

It is important to note that, for the \(27\ \mathrm{Hz}\) pump excitation, the defect is successfully localized for all processing configurations at both defect locations (see first line in Table~\ref{tab:contrast_v0_versions} and Table~\ref{tab:sl_v0_versions}),  but with a significant increase in image quality with the optimized processings, which, again, is in good agreement between the median dot product.

More generally, the second defect location, outside the sensor network, yields lower contrast and a higher secondary-lobe amplitude. This degradation is expected because this configuration is less favorable in terms of diffraction effects and provides access only to the backscattered energy returning toward the sensor network, thereby reducing the information available for defect imaging. In addition, as expected, the \(-6\ \mathrm{dB}\) focal-spot shape is significantly larger for the second defect versus the first one, as shown in Figures \ref{fig:imaging_position_1} and \ref{fig:imaging_position_2} \(g\) to \(i\). For the latter, the focal spot approaches the diffraction limit, with a characteristic size of approximately \(\lambda/2\), whereas diffraction effects broaden and distort the focal spot for the second location.

Moreover, as shown in Figures \ref{fig:imaging_position_1}(f) and (i), two focal spots appear within the defect region. This may be related to the non-point-like nature of the defect and would be consistent with a spatially distributed variation of the contact conditions over the magnet--plate interface.

\renewcommand{\arraystretch}{1.2}
\begin{table}[htbp]
\centering
\small
\begin{tabular}{c|ccc|ccc}
\toprule
\textbf{Fréquence} & \multicolumn{3}{c|}{\textbf{Position 1}} & \multicolumn{3}{c}{\textbf{Position 2}} \\
& \( {V}^1_{mn} \) & \( \tilde{{V}}^1_{mn} \) & \( \tilde{\tilde{{V}}}^1_{mn} \)
& \( {V}^1_{mn} \) & \( \tilde{V}^1_{mn} \) & \( \tilde{\tilde{{V}}}^1_{mn} \) \\
\midrule
27 Hz
& 12.4 & 31.9 & 31.9
& 8.8 & 27.4 & 25.8 \\
640 Hz
& 17.6 & 16.9 & 35.7
& -- & 20.6 & 22.8 \\
\bottomrule
\end{tabular}
\caption{Comparison of the image contrast obtained using different processing applied to the ultrasonic vectors \(\boldsymbol{V}_{mn}^{1}\), depending on whether resynchronization and polarity correction are applied. Higher values indicate better imaging performance.}
\label{tab:contrast_v0_versions}
\end{table}

\renewcommand{\arraystretch}{1.2}
\begin{table}[htbp]
\centering
\small
\begin{tabular}{c|ccc|ccc}
\toprule
\textbf{Frequency} & \multicolumn{3}{c|}{\textbf{Position 1}} & \multicolumn{3}{c}{\textbf{Position 2}} \\
& \( {V}^1_{mn} \) & \( \tilde{{V}}^1_{mn} \) & \( \tilde{\tilde{{V}}}^1_{mn} \)
& \( {V}^1_{mn} \) & \( \tilde{{V}}^1_{mn} \) & \( \tilde{\tilde{{V}}}^1_{mn} \) \\
\midrule
27 Hz    
& -1.4& -10.4 & -10.4
& -3.5 & -6.2 & -6.9 \\
640 Hz   
& -4.1 & -0.7 & -6.4
& +1.3 & -4.7 & -5.6 \\
\bottomrule
\end{tabular}

\caption{Secondary-lobe levels (in dB) obtained using different processing applied to the ultrasonic vectors \(\boldsymbol{V}_{mn}^{1}\). Lower values indicate better imaging performance.}
\label{tab:sl_v0_versions}
\end{table}

\subsection{Noise pump}
\label{sec:result_noise}

\begin{figure}[htbp]
    \centering
   {\includegraphics[height=0.26\textheight]{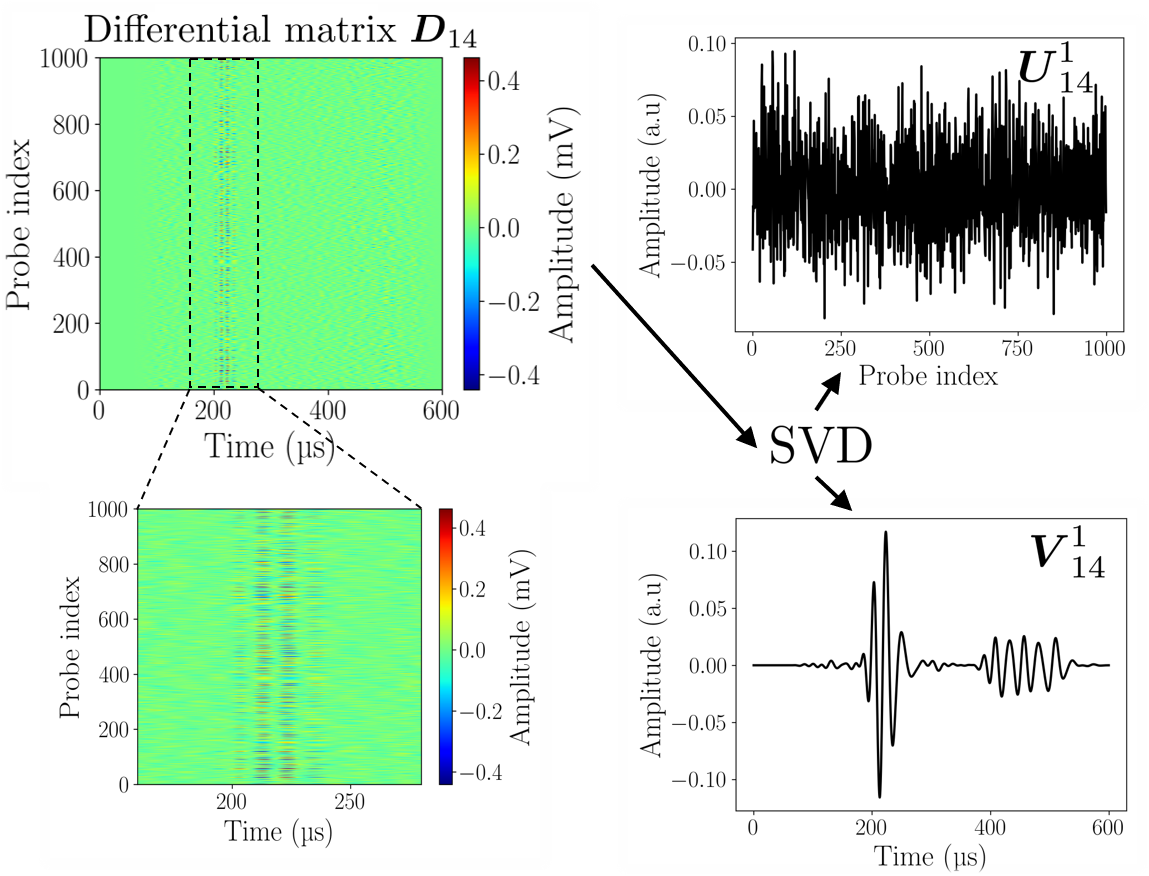}}
    \caption{Extraction of the modulation vector \(\boldsymbol{U}_{14}^{1}\) and the ultrasonic vector \(\boldsymbol{V}_{14}^{1}\) from the differential matrix \(\boldsymbol{D}_{14}\), corresponding to transmitter \(m=1\) and receiver \(n=4\), for a random pump excitation spanning \(100\)--\(1000\ \mathrm{Hz}\) and the defect at position 1.}
    \label{fig:random_pump_difference_matrix}
\end{figure}

In this section, the monochromatic pump is replaced by a random excitation in the frequency range \(100\)--\(1000\ \mathrm{Hz}\). The other experimental parameters are unchanged (\(N=1000\) probes, probe frequency \(50\ \mathrm{kHz}\), see section \ref{sec:setup}).
As shown in Figure \ref{fig:random_pump_difference_matrix}, the differential
matrix \(\boldsymbol{D}_{41}\) exhibits a random modulation that is
successfully separated from the propagative ultrasonic response.

\begin{figure}[t]
    \centering
   {\includegraphics[height=0.30\textheight]{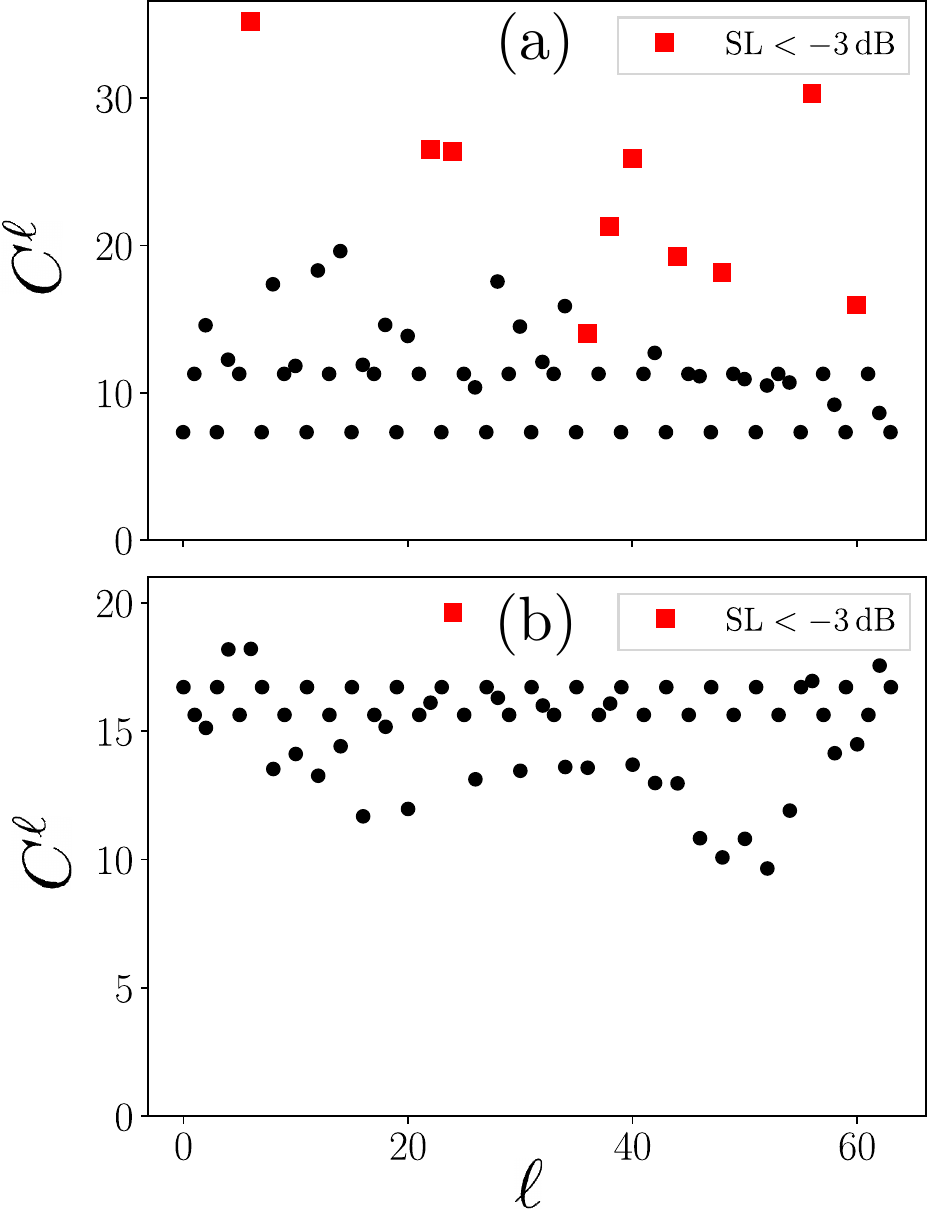}}
    \caption{Pseudo-contrast calculated for the different tested sign-correction combinations \(\ell\) under random pump excitation. Combinations for which the secondary-lobe level remains below \(-3\ \mathrm{dB}\) are shown in red. (a) Position 1. (b) Position 2.}
    \label{fig:random_pump_modulation_amplitude}
\end{figure}

\begin{figure}[htbp]
    \centering
   {\includegraphics[height=0.40\textheight]{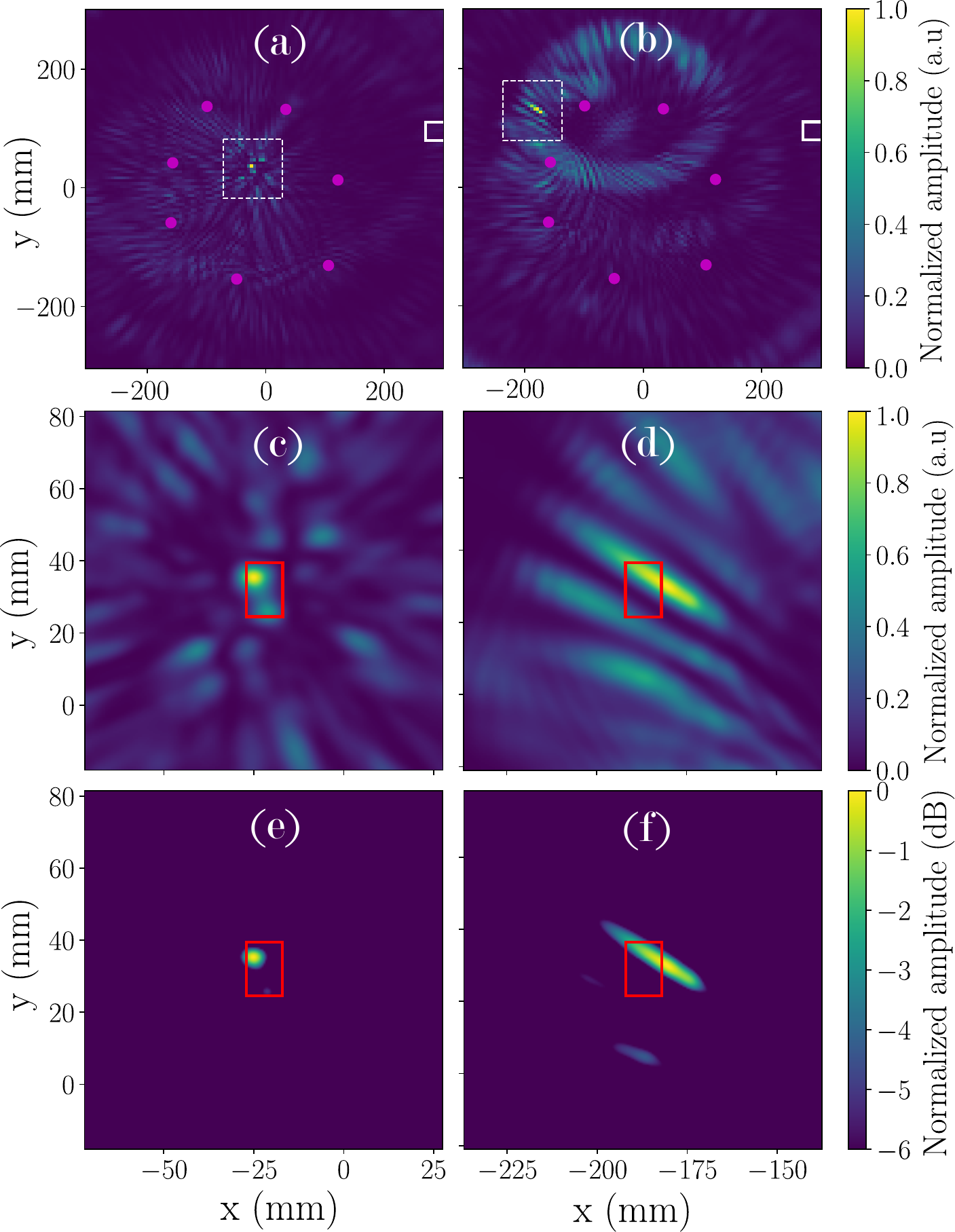}}
    \caption{Imaging results under random pump excitation ranging from 100 Hz to 1000 Hz. (a) Position 1. (b) Position 2. (c) Zoomed view of position 1. (d) Zoomed view of position 2. (e) \(-6\ \mathrm{dB}\) zoomed view of position 1. (f) \(-6\ \mathrm{dB}\) zoomed view of position 2.}
    \label{fig:random_pump_imaging}
\end{figure}

The pseudo contrast obtained for each tested polarity-correction combination is presented in Figure \ref{fig:random_pump_modulation_amplitude}. Combinations yielding a secondary-lobe level below \(-3\ \mathrm{dB}\), corresponding to an exploitable dynamic range, are displayed as red squares. For the first defect location, \(10\) out of the \(64\) combinations satisfy this criterion, compared to only one for the second location, further illustrating the less favorable imaging configuration of the latter. For each defect location, the image exhibiting the highest pseudo-contrast among the exploitable combinations is shown in Figure \ref{fig:random_pump_imaging}.

Image-quality metrics are reported in Table~\ref{tab:random}. The defect is detected successfully with contrast and dynamic range comparable to those obtained with a monochromatic pump. As in the monochromatic case, the second defect location yields lower contrast and a poorer dynamic range, reflected by a higher secondary-lobe amplitude.
It is worth noting that the approach used for arbitrary pump excitation is compatible with a varying time interval \(\Delta T\) between two probes. It is thus robust to possible slow clock derivation if the measurements span over a very long period of time when vibrations undergone by a structure are used as a pump.

\renewcommand{\arraystretch}{1.2}
\begin{table}[htbp]
\centering
\small
\begin{tabular}{c|c|c}
\toprule
 & \textbf{Position 1} & \textbf{Position 2} \\
\midrule
Contrast & 34.7 & 19.0 \\
Secondary lobe (dB) & -6.2 & -4.9 \\
\bottomrule
\end{tabular}

\caption{Contrast and secondary-lobe image-quality metrics for both defect locations under random pump excitation.}
\label{tab:random}
\end{table}

\section{Conclusion} 

This paper presented a coherent extraction approach for the amplitude modulation undergone by ultrasonic probes under low-frequency pumping, enabling reference-free contact-defect imaging with asynchronous transmitters. We first introduced the differential-matrix formalism and showed that, under the assumption of amplitude-only modulation, the theoretical differential matrix for a given transmitter/receiver pair is of rank one. A singular value decomposition is therefore a natural approach for extracting the probe modulation from the experimental differential matrix. Assuming that the defect-induced modulation is carried by the first singular value, the ultrasonic vector \(\boldsymbol{V}^{1}\) carries the ultrasonic propagation of the modulated probes and the defect scattering response, which are common to all pump phases at the defect up to a multiplicative scalar factor, since no phase modulation was assumed. Owing to the expected rank-one structure, these scalar factors correspond precisely to the amplitude modulation undergone by the probes and are carried by the modulation vector \(\boldsymbol{U}^{1}\), which describes the normalized amplitude modulation across the different pump phases. The overall amplitude modulation process is carried by the associated singular value $\Sigma_1$.  This decomposition was first illustrated using monochromatic pump excitations and an artificial contact defect on an anisotropic composite plate. The defect was successfully localized at both investigated positions and pump frequencies by using the \(\boldsymbol{V}^{1}\) vectors for coherent beamforming, while the \(\boldsymbol{U}^{1}\) vectors were used for inter-transmitter resynchronization and for correcting the SVD polarity ambiguity affecting both \(\boldsymbol{U}^{1}\) and \(\boldsymbol{V}^{1}\). A metric based on the similarity and phase relationship of the \(\boldsymbol{U}^{1}\) vectors was also introduced. It is intrinsically linked to the consistency of the experimental data with the theoretical model, and was shown to provide a relevant indicator of the resulting reconstructed coherent image quality. Finally, coherent imaging was demonstrated under a broadband random pump excitation spanning \(100\)--\(1000\ \mathrm{Hz}\), representative of the vibration bandwidth encountered in aeronautical structures. In this case, inter-transmitter resynchronization is no longer applicable because of the absence of pump periodicity, and an alternative approach based on an image-contrast criterion was proposed to resolve the SVD polarity ambiguity. The defect was successfully localized at both positions, with image contrast and dynamic range comparable to those obtained under monochromatic pump excitation. These results extend the applicability of the proposed approach toward measurements performed under passive broadband vibration. Such broadband excitation is also particularly attractive for real contact defects, for which the pump frequency maximizing the nonlinear response is generally unknown. The extension of the present approach to real contact defects, such as impact damage, will therefore be investigated in future work.

\subsection{Acknowledgements}
In this paper, AI tools were used solely for minor language editing to improve the fluency of selected sentences. All scientific ideas and developments, including algorithm development, data analysis, and figure preparation, were carried out by the authors without the use of AI tools.

\section*{Statements and Declarations}

\subsection*{Ethical considerations}
Not applicable.

\subsection*{Consent to participate}
Not applicable.

\subsection*{Consent for publication}
Not applicable.

\subsection*{Declaration of conflicting interest}
The authors declared no potential conflicts of 
interest.

\subsection*{Funding statement}
The authors received no financial support for the 
research, authorship, and/or publication of this article.

\subsection*{Data availability}
The data of this study are available upon reasonable request.

\bibliographystyle{SageV}
\bibliography{biblio_v_final.bib}

\end{document}